\documentclass[12pt]{article}

\usepackage[utf8]{inputenc}
\usepackage{tgtermes}
\usepackage[margin=1in]{geometry}

\usepackage{setspace}
\usepackage{titling}

\usepackage{amsmath,amssymb}
\usepackage{graphicx}
\usepackage{float}
\usepackage{multirow}
\usepackage[inline]{enumitem}

\usepackage[table]{xcolor}

\usepackage{xr}
\usepackage[colorlinks=true,
            linkcolor=blue,
            urlcolor=blue,
            filecolor=magenta]{hyperref}

\usepackage[margin = 1in]{geometry}

\begin{document}

\doublespacing

\title{Small sample clinical trial design and analysis when including external data with longitudinal measurements}

\author{Emily K. Roberts$^{1*}$, Tzu-Hsuan Lin$^2$, Jeremy M. G. Taylor$^2$\\
$^1$Department of Biostatistics, University of Iowa, Iowa City, IA, USA\\
$^2$Department of Biostatistics, University of Michigan, Ann Arbor, MI, USA\\
$^{*}$145 N. Riverside Dr. Iowa City, IA 52242\\
$^{*}$Corresponding author: emily-roberts-1@uiowa.edu
}

\date{}

\maketitle

\vspace{-.8in}

\section*{Abstract}
Randomized clinical trials (RCTs) for rare diseases often enroll small numbers of participants, making efficient estimation of treatment effects a primary challenge. When longitudinal measures are available, model-based approaches may improve precision, and externally controlled trials integrating historical or co-data similarly offer the opportunity to increase precision and power to detect treatment effects. We propose a mixed-model-based estimation framework that constructs treatment effect estimates using subject-specific random effects while borrowing information from external controls to estimate population-level quantities. Our proposed estimation method uses Best Linear Unbiased Predictor (BLUP) estimates from the RCT cohort to construct the treatment effect estimate. The proposed model formulation improves robustness by allowing selected fixed effects to differ between populations, including separate random effects for before and after treatment intervention, and using a James-Stein style shrinkage estimator. We examine multiple trial designs in a repeated measures setting, including a standard RCT, RCT with pretreatment measurements, and crossover or delayed start designs, and we compare analysis strategies such as two-group comparisons to the model-based approaches. In a simulation study we investigate bias, efficiency, mean square error, confidence interval coverage, power, and robustness of different designs and analysis approaches. A key advantage of the framework is its ability to accommodate irregularly spaced measures arising from differing observation schedules between RCT and external cohorts. Results show efficiency gains in small sample trials, with the proposed estimator showing robustness under several forms of mismatch between data sources. We provide recommendations for small-sample trial design and analysis, along with R code to support implementation.

\section*{Keywords}
externally controlled, historical borrowing, mixed models, randomized trials, repeated measures

\newpage

\section{Introduction}

In clinical research, there is a growing interest and need for methods and guidance to integrate external, historical, or co-data into Randomized Clinical Trials (RCTs) and statistical models. Borrowing data from external controls can improve the precision of treatment effect estimates. This need is particularly evident in the study of rare diseases, where the low number of eligible patients often leads to small sample sizes. While standard two group comparisons are known to produce unbiased results on average, there is room for improvement with regard to mean square error (MSE), by reducing variance when incorporating external controls.

Literature on borrowing external data into trials dates back to Pocock (1976). Since then, several innovative approaches have been proposed (see Viele et al., 2014, Neuenschwander et al. 2016). Many methods can broadly be viewed as addressing either confounding between data sources or as targeting the bias-variance tradeoff by borrowing external information. James-Stein-type estimators have been proposed to balance this trade-off through adaptive shrinkage, potentially accepting a small amount of bias to substantially reduce variance and MSE (James and Stein, 1961; Green and Strawderman, 1991; Rosenman et al. 2023; Han et al., 2024). 

Causal inference techniques have been developed for single-arm trials, such as digital twins (Croatti et al. 2020), virtual control approach, and targeted maximum likelihood estimator (Fang and Zhong 2023). Propensity score methods, including inverse probability weighting (IPW), attempt to adjust for measured differences between trial participants and external controls by reweighting observations to target a common population under assumptions of exchangeability (Rosenbaum and Rubin, 1983; Robins et al., 2000). Bayesian frameworks have gained popularity (Zhang et al. 2022), with methods including power priors to down-weight historical data (Ibrahim and Chen, 2000; Qi et al. 2022; Wang et al. 2019), change point models (Monseur et al. 2022), and hierarchical models for response rates (Fouarge et al. 2021). Estimators have been developed for robustness against possible model misspecification, and work using techniques such as the augmented IPW estimator (Karlsson et al. 2024) or the QR-learner provides some robustness guarantees in the presence of misalignment between the RCT and external data (Karlsson et al. 2025). Others have incorporated machine learning to predict potential outcomes (Gagnon-Bartsch et al. 2023).
More recently, causal inference methods have been developed that explicitly incorporate external control data in randomized trials with longitudinal outcomes, formalizing treatment effect estimation under assumptions linking the randomized and external datasets (Zhou et al. 2025). Software implementations such as the rdborrow R package further demonstrate the practical feasibility of applying causal estimators in this setting (Shi et al. 2025). Recent work to increase precision has demonstrated that valid causal estimation remains possible after crossover by leveraging external longitudinal controls (Zhou et al. 2024). 

Existing work has largely focused on estimator construction, with less attention to trial design choices prior to analysis such as the value of collecting pretreatment measurements, the use of crossover or delayed-start designs, and how these affect analysis strategies and performance in small samples  of rare disease trials. This paper proposes a model-based estimation framework for externally controlled randomized trials with longitudinal outcomes. The primary methodological contribution of this work is an estimation framework designed to improve efficiency while maintaining robustness to differences between the randomized trial population and the external control population. This framework is designed to be robust when external controls may differ from RCT participants through BLUPs derived from RCT participants, allowing fixed effects to differ across populations, separate random effects governing pre-and post-intervention trajectories, and a shrinkage estimator that adaptively pulls the model-based estimate toward a purely RCT-based estimate when the two disagree. We evaluate the efficiency and robustness of this framework across several trial designs, including baseline measures and crossover settings, and compare to more simple approaches.

Our general framework is motivated by a potential clinical trial for Duchenne muscular dystrophy, a rare type of progressive muscular degeneration in children. To demonstrate the effectiveness of new treatments, RCTs are required to evaluate a new experimental gene therapy versus placebo or current standard clinical management. The outcome North Star Ambulatory Assessment or NSAA, is a continuous, functional measure of mobility and strength commonly used as an indication of disease progression. Given the rarity of the disease with limited established, effective treatments plus the rich source of longitudinal information on this limited number of patients, more efficient methods are necessary to obtain a sufficiently precise treatment effect estimate. 

In the remainder of this paper, Section 2 describes the study setting and general longitudinal model. Section 3 presents the DMD-specific model formulation and estimation procedure. Section 4 defines the treatment effect estimand and estimation approaches. Section 5 describes the simulation study design, Section 6 presents results, and Section 7 combines these findings and future work.

\section{Study design and longitudinal model formulation}

\subsection{Study design}

We consider a setting in which longitudinal measurements of a continuous
outcome are available from two sources: a planned randomized controlled
trial (RCT) and an external cohort of untreated individuals, which we
refer to as natural history (NH) data. The RCT has a control arm and an
intervention arm, with total sample size $n_{RCT}$; the external cohort
contributes $n_{NH}$ untreated individuals. In this disease setting there is a well defined time-zero, or origin time $O_i$, which may be birth of the person or time of disease diagnosis depending on the setting. We denote by
$a_{ij}$ the time elapsed since $O_i$ at measurement $j$ for subject $i$.

The NH study has longitudinal measurements, denoted by $Y_i(a_{ik})$, $k=1,\ldots,R_i^{NH}$ for the $k^{th}$ NH measurement for subject $i$ at age $a_{ik}$ since we consider $O_i$ birth in this cohort. There are covariates denoted by $W_i$, which do not change during the course of the data collection such as gender, category of disease, or prior treatments. In the RCT the available data will be longitudinal measurements of $Y$, both before and after the intervention with $R_i^{RCT}$ measurements for subject $i$, baseline covariate $W_i$, the age of randomization $S_i$ and the time after randomization $V_i$ at which the intervention is given. The distribution of the number of measurements $R_i$ may be very different in the NH study compared to the RCT, and the spacing between measurements may also differ. The number of measurements and the exact timing of these measurements is a design consideration in the RCT, which will be our main focus for $R_i$ in the remainder of the paper. We will assume there is considerable overlap between the age distribution at randomization in the RCT and the age distribution at entry in the NH study, similar to the positivity assumption in causal inference. We will consider different choices for these distributions for the muscular dystrophy example.

 A central assumption underlying our approach is {exchangeability} between the untreated RCT participants and the external cohort, where conditional on measured covariates and the model parameters described below, the outcome trajectories of untreated individuals are assumed to arise from a common underlying process regardless of data source. This assumption is the basis for combining the two sources of information, and we describe some allowances for some departures from strict exchangeability. 

\subsection{General longitudinal model}

The proposed framework will incorporate three features designed to improve robustness to differences between the RCT and external populations: treatment effect estimation based on subject-specific random effect predictions for RCT participants, allowance for selected fixed effects to differ across populations, and separate random effect structures before and after treatment initiation. 

 The data from the NH study follow a natural history model, which is well described by a random effects model of the form

\begin{equation}
\begin{split}
  Y_i(a_{ik}) ={}& \mu_0^N + X_i(a_{ik}) \beta^{(0)} + W_i \gamma + Z_i(a_{ik}) b_i^{(0)} + e_{ik} \\
  ={}& m^{(0)}(a_{ik}, W_i, \mu_0^N, \beta^{(0)}, b_i^{(0)}) + e_{ik}
\end{split}
\end{equation}

Where $X_i$ and $Z_i$ are design matrices that determine the trajectory of $Y$ in the absence of the intervention. The superscripts $(0)$ indicate that the parameters and random effects are from the period prior to any intervention. 

Let $t$ denote the time since randomization in the RCT. Prior to the intervention in the RCT each person's $Y$ values will follow the same natural history model, with a possibly different intercept.

\begin{equation}
\begin{split}
  Y_i(t_{ij}) ={}& \mu_0^R + X_i(S_i+t_{ij}) \beta^{(0)} + W_i \gamma + Z_i(S_i+t_{ij}) b_i^{(0)} + e_{ij} \\
  ={}& m^{(0)}(S_i+t_{ij}, W_i, \mu_0^R, \beta^{(0)}, b_i^{(0)}) + e_{ij}
\end{split}
\end{equation}

After the intervention ($t_{ij} > V_i$), the trajectory of $Y$ will follow a modified random effect model, governed by different fixed effects parameters $\beta^{(1)}$ and random effect parameters $b_i^{(1)}$. The effect of the intervention on the population mean trajectory is determined by the difference between $\beta^{(1)}$ and $\beta^{(0)}$, and the effect of the intervention on subject $i$ trajectory relative to the population mean is determined by the difference between $b_i^{(1)}$ and $b_i^{(0)}$. The form of the model after the intervention is 

\begin{equation}
Y_i(t_{ij}) = m^{(1)}(S_i+t_{ij}, W_i, V_i, \mu_0^R, \beta^{(0)}, \beta^{(1)}, b_i^{(0)}, b_i^{(1)})  + e_{ij}
\end{equation}
where 

\begin{equation}
\begin{split}
  m^{(1)}(&S_i+t_{ij}, W_i, V_i, \mu_0^R, \beta^{(0)}, \beta^{(1)}, b_i^{(0)}, b_i^{(1)}) \\
  ={}& \mu_0^R + X_i(S_i+V_i) \beta^{(0)} + X^1_i(t_{ij}-V_i) \beta^{(1)} + W_i \gamma 
  + Z_i(S_i+V_i) b_i^{(0)} + Z^1_i(t_{ij}-V_i) b_i^{(1)}
\end{split}
\end{equation}

where $X^1$ and $Z^1$ are additional parts of the design matrices.
In these models the random effects $(b_i = (b_i^{(0)},b_i^{(1)}))$ are mean zero multivariate normal and the measurement error term $e_{ij} \sim N(0,\sigma_e^2)$.
A specific example of the random effects models for the muscular dystrophy example will be given in section 3.

\section{Application to Duchenne Muscular Dystrophy}

We now customize the general framework of Section 2 to the motivating application in Duchenne muscular dystrophy (DMD; McDonald et al 2020; Mendell et al. 2021). Here time-zero is birth, age is the time scale, and the longitudinal outcome $Y$ is the North Star Ambulatory Assessment (NSAA) score. Based on published natural history studies (Muntoni et al. 2022, Muntoni et al. 2023), untreated NSAA trajectories are well described as quadratic in age, and we adopt this specification for both the NH and RCT untreated trajectories, with a random intercept and slope capturing subject-specific deviations.

\subsection{Model specification}

Under this specification, $X_i(a) = (1, a, a^2)$ and $Z_i(a) = (1,a)$, so that the untreated (pre-intervention) trajectory for subject $i$ at age $a$ is
\begin{equation}
m^{(0)}(a) = \mu_0 + \beta_1^{(0)} a + \beta_2^{(0)} a^2 + b_{0i}^{(0)} + b_{1i}^{(0)} a,
\end{equation}
where $\mu_0$ is $\mu_0^N$ or $\mu_0^R$ depending on whether subject $i$ is from the NH study or the RCT. Additional covariates $W_i$, such as sex or baseline disease characteristics, can be incorporated through the fixed effect $\gamma$ as in the general model, but are excluded from the notation here. 

\begin{figure}[H] 
 \centering
 \includegraphics[width = 5in]{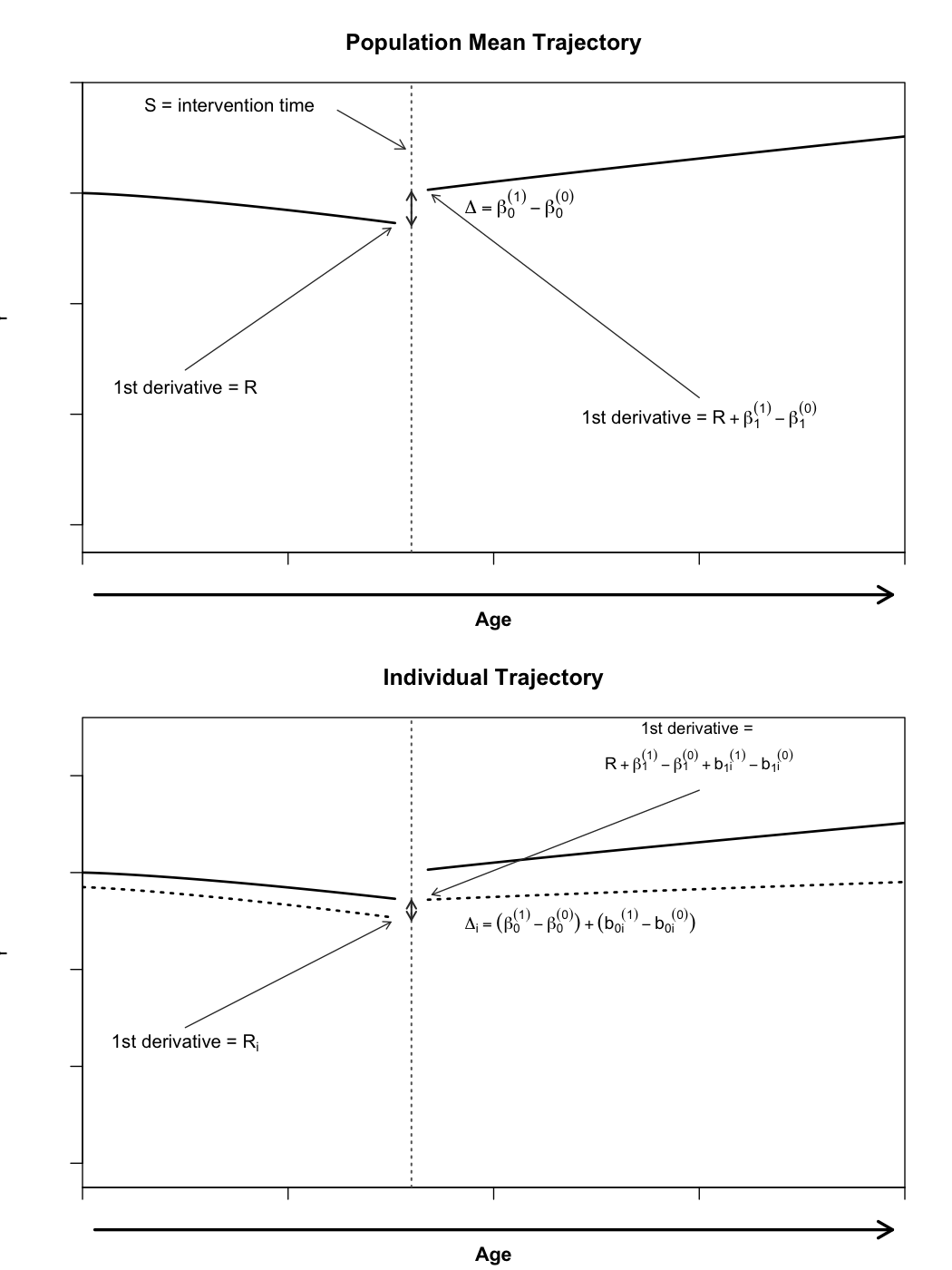}
\caption{Example trajectories of outcome data to demonstrate the effect of the intervention on the outcome variable for the population and for an individual. There is an immediate jump and a change in the first derivative at the time of the intervention.}
\label{fig:Figure1b}
 \end{figure}

Each subject conceptually has two pairs of (correlated) random effects. At the time of intervention, the trajectory acquires a new random intercept and slope, $b_{0i}^{(1)}$ and $b_{1i}^{(1)}$, and new fixed effects $\beta_0^{(1)}, \beta_1^{(1)}$, while the pre-intervention linear trend is frozen at its value at the time of intervention. The magnitude of the immediate (intercept) jump at intervention is
\begin{equation}
\left(\beta_0^{(1)} - \beta_0^{(0)}\right) + \left(b_{0i}^{(1)} - b_{0i}^{(0)}\right),
\end{equation}
where $\beta_0^{(0)} \equiv \mu_0^R$ for RCT subjects. The linear component of the trajectory changes from $\beta_1^{(0)} + b_{1i}^{(0)}$ (pre-intervention) to $\beta_1^{(1)} + b_{1i}^{(1)}$ (post-intervention), while the quadratic term $\beta_2 a^2$ continues to evolve smoothly through the intervention. In this setting, we assume $\beta_2$ is shared between arms across the pre- and post-intervention periods, reflecting the natural deceleration/acceleration in disease progression with age, and is not itself altered by treatment. A diagram showing the effect of the intervention on the population mean and for an individual subject is shown in Figure \ref{fig:Figure1b}.

\subsection{Trajectories by arm}

Table \ref{tab:Table1} gives the resulting trajectory for $Y_i$ at age $S_i + t$, for a subject randomized at age $S_i$, as a function of arm assignment $z^*$ and (where relevant) crossover time $V_i$.
\begin{table}[H]
 \centering
 \begin{tabular}{c|c}
 Participant description & Value of $Y$ at time $t$ after randomization \\
 (randomized at age $S_i$) & \\ \hline
 baseline, general form & $Y_i(z^*,t=0,S_i) = \mu_0^R + \beta_1^{(0)}S_i + \beta_2 S_i^2 + b_{0i}^{(0)} + b_{1i}^{(0)}S_i + e_{ij}$ \\ \hline
 randomize to $z^*=0$ & $Y_i(0, t, S_i) = \mu_0^R + \beta_1^{(0)}(t + S_i) + \beta_2 (t + S_i)^2 + b_{0i}^{(0)} + b_{1i}^{(0)}(t + S_i) + e_{ij}$ \\ \hline
randomize to $z^*=0$, & \multirow{2}{*}{\tiny{$
Y_i(z^*,t,S_i) =
\begin{cases}
\mu_0^R +\beta_1^{(0)}(t+S_i)+\beta_2(t+S_i)^2 +b_{0i}^{(0)} +b_{1i}^{(0)} (t+S_i) + e_{ij}& t\leq V_i\\[4pt]
\beta_1^{(0)}(V_i+S_i)+ \beta_0^{(1)} +\beta_1^{(1)} (t-V_i)+\beta_2(t+S_i)^2+b_{1i}^{(0)}(V_i+S_i)+b_{0i}^{(1)}+b_{1i}^{(1)}(t-V_i) + e_{ij} & t > V_i
\end{cases}$}} \\
crossover at $V_i$ & \\ \hline
 randomize to $z^*=1$ & $Y_i(1, t, S_i) = \beta_0^{(1)} + \beta_1^{(0)} S_i + \beta_1^{(1)} t + \beta_2 (t + S_i)^2 + b_{0i}^{(1)} + b_{1i}^{(0)} S_i + b_{1i}^{(1)}t + e_{ij}$ \\
 \end{tabular}
 \caption{Trajectory of $Y$ (NSAA score) for DMD trial participants under the quadratic specification of the model, by arm and (for the delayed-treatment arm) crossover status. $t$ denotes time after randomization.}
 \label{tab:Table1}
\end{table}

\section{Estimand and comparison estimation approaches}

We now define the treatment effect estimand and show how estimates of quantities from the model can be used to estimate treatment effects. The endpoint of the trial will be assessed as the treatment effect at time $\tau$ after randomization. To first define the estimand we will assume that the trial does not allow crossovers, i.e. $V_i=0$ for subjects in the treatment arm and $V_i= \infty$ for all subjects in the control arm (though certain scenarios will allow for this possibility after time $\tau$). Using potential outcomes notation, the treatment effect for subject $i$ at time $\tau$ is 
\begin{equation}
Q_i = Y_i^{(1)} (\tau) - Y_i^{(0)}(\tau)
\end{equation}
We note that subtracting off the baseline value gives the same counterfactual value
\begin{equation}
Q_i = (Y_i^{(1)} (\tau) - Y_i^{(1)} (0) ) - (Y_i^{(0)}(\tau) - Y_i^{(0)}(0))
\end{equation}

\noindent The estimand is $E(Q_i),$ where the expectation is taken over the distributions in the RCT population. Taking the expectation with respect to the error distribution gives 
\begin{equation}
E_e(Q_i) = m^{(1)}(S_i + \tau, W_i, 0, \mu_0^R, \beta^{(0)},  \beta^{(1)}, b_i^{(0)},b_i^{(1)})
-
m^{(0)}(S_i + \tau, W_i, \mu_0^R, \beta^{(0)}, b_i^{(0)})
\end{equation}

{These expectations are intended to be general in that they do not rely on model specification or estimation methods. These estimates can be calculated from empirical means in a simple case. Using our specific model assumptions, we get (10)--(12), which are less general.}

Because of the linear additive form of the model, $E_e(Q_i)$ can be written as
\begin{equation}
H(S_i,\tau, \beta^{(0)}, \beta^{(1)}, b_i^{(0)} , b_i^{(1)})
\end{equation}
for the general longitudinal model this equals 

\begin{equation}
  X_i(S_i) \beta^{(0)} + X^1_i(\tau) \beta^{(1)} + Z_i(S_i) b_i^{(0)} + Z^1_i(\tau) b_i^{(1)}
  - X_i(S_i+\tau) \beta^{(0)} - Z_i(S_i+\tau) b_i^{(0)}
\end{equation}
Then the estimand is the expected value of {$H(S_i,\tau, \beta^{(0)}, \beta^{(1)}, b_i^{(0)} , b_i^{(1)})$} over the joint distribution of $S_i, b_i$ in the RCT population, which we write as
\begin{equation}
H(\tau) = E_{S_i,b_i}[ H(S_i,\tau, \beta^{(0)}, \beta^{(1)}, b_i^{(0)} , b_i^{(1)}) ] 
\end{equation}

Possible model-based estimates of $H(\tau)$ plug in estimates for $\beta^{(0)}, \beta^{(1)}, b_i^{(0)}, b_i^{(1)}$ and then averaging $H(S_i,\tau, \beta^{(0)}, \beta^{(1)}, b_i^{(0)} , b_i^{(1)})$ over either the RCT study subjects (estimator B below) or the pooled set of subjects from both the NH and RCT studies, while a simpler alternative would plug in estimates for  $\beta^{(0)}, \beta^{(1)}$ but use zero for $b_i^{(0)} , b_i^{(1)}$ (estimator A below).

Simple empirical estimates of $H(\tau)$ that do not make use of the longitudinal model or the NH study data, would be a simple difference between the average of $Y_i(\tau)$ in the intervention arm and the control arm (estimator C below), or the difference in the averages after first subtracting off the baseline values (estimator D below).

\begin{enumerate}[label=(\Alph*)]
\item MB(Pop), Model-based (population) estimate: $(\hat{\beta}_0^{(1)} ) -(\hat{\beta}_0^{(0)} )+((\hat{\beta}_1^{(1)} ) -(\hat{\beta}_1^{(0)} )) \tau$

\item MB(SS), Model-based (subject specific) estimate: Difference in average of fixed effects and random effects estimates (i.e. average of $(\hat{\beta}_0^{(1)}) -(\hat{\beta}_0^{(0)}) +((\hat{\beta}_1^{(1)} ) -(\hat{\beta}_1^{(0)} ) ) \tau+ (\hat{b}_{0i}^{(1)}) -(\hat{b}_{0i}^{(0)}) +((\hat{b}_{1i}^{(1)}) -(\hat{b}_{1i}^{(0)})) \tau$ across all individuals in RCT, similar to a sample average treatment effect)

\item Emp, Empirical, mean difference: Difference in observed value of $Y$ at $\tau$ for individuals in the RCT (i.e. average of $Y$ values at $\tau$ for everyone in arm $z=1$ minus average of $Y$ values at $\tau$ for everyone in arm $z=0$, including crossover where available) 

\item Emp(B), Empirical, baseline adjusted difference: Difference in observed value of $Y$ at $\tau$ for individuals in the RCT where $Y$ is replaced by $Y$ - $Y_B$, $Y_B$ is the individual's baseline value (including crossover where available)

\end{enumerate}

We also consider two further strategies, denoted $A'$ and $B'$, which allow the models to differ between RCT and natural history or historical data groups using additional intercept terms, denoted as (MB(Pop)') and (MB(SS)'): Similar to MB(Pop) and MB(SS) above, with inclusion of an extra parameter $\beta_0^{NH}$ into the model, to allow the historical data to have a different intercept.

If the assumptions used to combine the RCT and external control data are not fully satisfied, the simpler estimator based solely on the randomized trial may be more robust. To provide a compromise between efficiency and robustness, we consider a James-Stein type shrinkage estimator that combines the model-based and empirical estimates of the treatment effect. We evaluated this approach as an exploratory alternative to the individual estimators. Let $\hat H_{MB}$ denote the proposed model-based estimate of the treatment effect at time $\tau$, and let $\hat H_{Emp}$ denote the empirical estimate based on the difference from baseline using only the RCT data. We define the shrinkage estimator as \[ \hat H_{JS} = w\hat H_{Emp} + (1-w) \hat H_{MB}, \] where $0 \le w \le 1$ is a shrinkage weight. This estimator may be viewed as shrinking the model-based estimate toward the empirical estimate. When the model-based estimate and empirical estimate are similar, little shrinkage is applied. When the two estimates differ substantially, which could indicate violation of exchangeability assumptions or model misspecification, greater shrinkage may improve robustness with respect to the RCT and external control populations. Following the James-Stein framework, we define \[ w = \left( 1- \frac{c\hat{\sigma}^2} {\left( \hat H_{MB} - \hat H_{Emp} \right)^2} \right)_+ , \] where $c$ is a pre-specified constant, $\hat{\sigma}^2$ is an estimate of the residual variance from the fitted mixed model, and $(x)_+ = \max(x,0)$. The estimator targets the average treatment effect in the RCT population, while allowing a data-adaptive trade-off between the efficiency of the model-based estimator and the unbiasedness of the empirical estimator. In settings where the model-based and empirical estimates differ, the estimator is pulled toward the empirical estimate, potentially reducing sensitivity to  differences between the RCT and external control populations. In a different, but related setting under certain assumptions, it has been shown (Han et al., 2025) that the JS has a guaranteed smaller MSE than the simple empirical estimator when an appropriate small value of c is chosen. We do not have a theoretical guarantee in our setting and instead evaluate the performance through simulation. The choice of the shrinkage constant remains an open question, and in our simulations we used $c=10$.

The variances for Methods Emp and Emp(B) are based on the simple formula for the difference in means of two independent samples. The asymptotic variance of the estimates for Method MB(Pop) is directly obtained from the software's output, while the formula for the variance for Method MB(SS), which involves $cov(\hat{
\beta}, \hat{b}_i)$, is shown in the Appendix.

\subsection{Estimation of longitudinal model parameters}

The longitudinal model described in Sections 2.2 and 3.1 is fit using the pooled RCT and NH datasets when available using all $n_{RCT} + n_{NH}$ subjects. Model parameters are estimated using residual maximum likelihood (REML) in R using the \texttt{lme4} package (Bates, et al. 2015). Subject-specific random effects are estimated using best linear unbiased predictions (BLUPs). Although model fitting uses the pooled dataset, treatment effect estimation is targeted to the RCT population through the BLUPs corresponding to RCT participants. Details of the mixed-model equations, computation of BLUPs, and variance estimation are provided in the Appendix.

\section{Evaluating Choices: Simulation Set up}

We conduct an empirical analysis and design our simulation study to evaluate design and robustness with real-world considerations to suggest best practices. Specifically, we simulate data under different clinical trial designs, meaning patients are enrolled, measured, and their data are analyzed in different ways. This allows us to assess how our proposed methods perform under different scenarios.

\begin{figure}[H] 
 \centering
 \includegraphics[width = 5in]{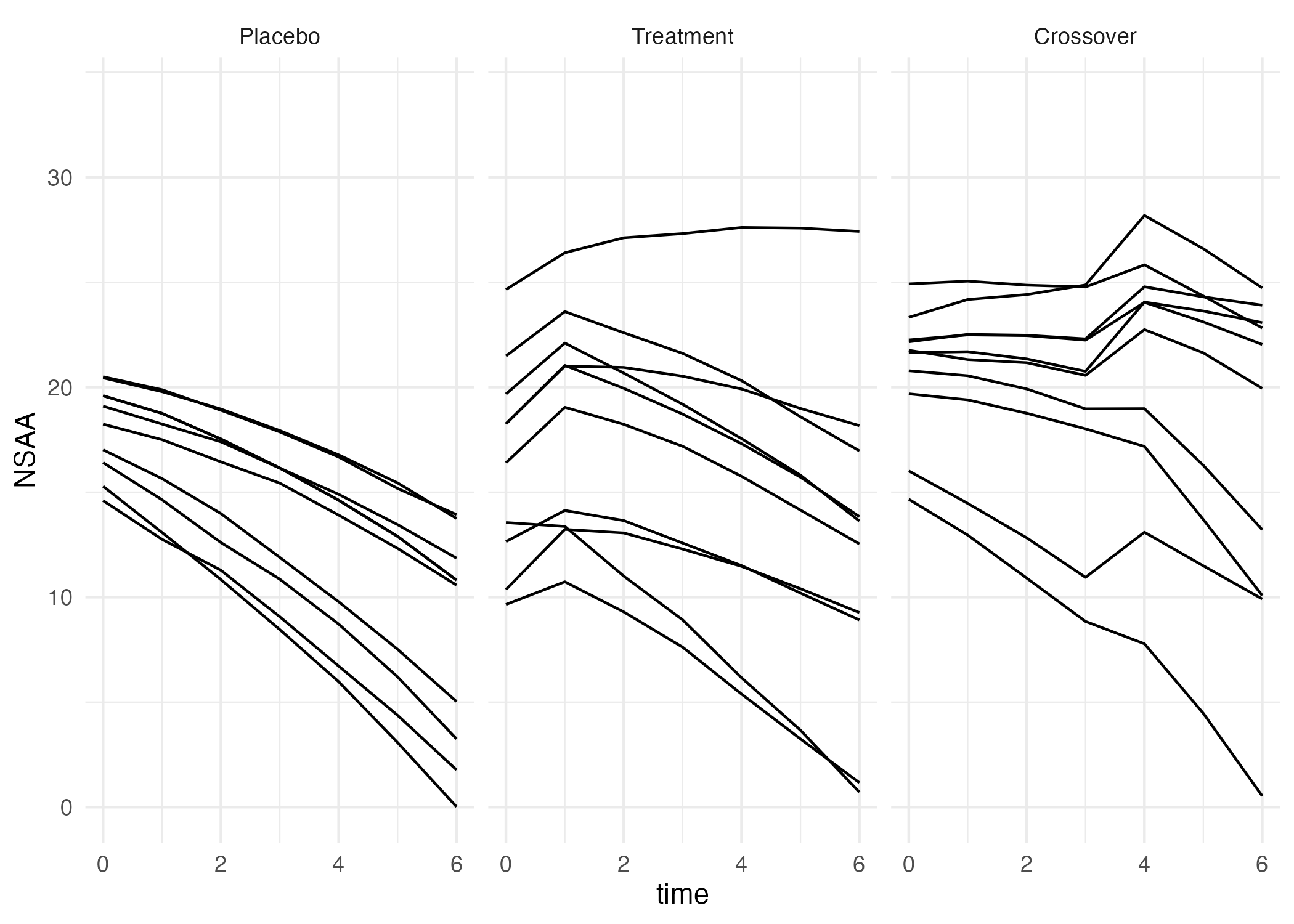}
\caption{Example trajectories of simulated outcome data over seven time points for three treatment arms: placebo, treated, and crossover. }
\label{fig:Figure1}
 \end{figure}

We evaluate both a small sample size of $n_{RCT} = 20$ for the RCT, and a moderate RCT sample size of $n_{RCT} = 100,$ and a larger $n_{NH} = 200$ for the natural history data. The generated data are summarized in Table \ref{tab:Table1}, and the parameter values are shown in Table \ref{tab:Table1a}. Figure \ref{fig:Figure1} illustrates example simulated data trajectories. In our first scenario, we simulate $R_i =$ seven repeated measurements. In most settings where crossover designs are considered, $V_i=3$ (immediately after the primary endpoint measurement). We replicate 1,000 datasets across simulations to assess bias, standard deviation of the estimates (SD), MSE and coverage rates. We also present the ratio of the average estimated SE (ASE) divided by the SD. Power and type I error of the hypothesis of no treatment effect are calculated using a Wald test based on the estimated standard error. For the type I error calculation, the observations are generated from a strong null hypothesis that all parameters and individual random effects after treatment do not change from their pretreatment values ($b_{0i}^{(0)}=b_{0i}^{(1)}$ and $b_{1i}^{(0)}=b_{1i}^{(1)}$). We monitor any warning messages produced by the software to determine the impact of non-identifiability of the parameters in the covariance matrix. For some of the designs, there may not be direct information in the data about some of the elements of the random effect covariance matrix $\Psi$. This type of non-identifiability may lead to warning messages regarding convergence of the algorithm for the datasets.

As a benchmark, we compare the performance of our proposed longitudinal model to a standard inverse probability weighting (IPW) analysis, a method commonly used in practice when integrating external control data. The IPW approach estimates a propensity score for cohort membership (RCT vs. natural history) using baseline age and baseline $Y$ as covariates, and the resulting inverse weights are used in the estimated treatment effect. {Details of the propensity score model and weight construction are provided in the Appendix.}

\begin{singlespace}
\begin{table}[ht]
\centering
 \begin{tabular}{c|r | c | r}
Parameter & Generating Value & Parameter & Generating Value\\ \hline
$n_{RCT}$ & 20, 100 & $\beta_0^{(0)}$ & 20.0 \\
$n_{NH}$ & 200 & $\beta_1^{(0)}$ & 0 \\
$V_i$ & 3 & $\beta_0^{(1)}$ & 23.0 \\
$R_i$ & 7 & $\beta_1^{(1)}$ &0.2 \\
$S_i$ & $\sim N(4,0.5^2)$ & $\beta_2$ & -0.1 \\
 && $\sigma_e$ & 0.5 \\

 \end{tabular}
 \caption{Tabular format of generating values of simulated data.}
 \label{tab:Table1a}
\end{table}
\end{singlespace}

\textbf{Delayed treatment start in the RCT}
Several key questions related to trial design are design-based, such as trial characteristics and the timing of measurements. We consider a crossover design of the study where placebo (inactive treatment) patients may switch over to active treatment at a pre-specified trial mid-point. We consider two designs: Either half of participants in the untreated group cross over at $V=3$ or no participants cross over. An illustration of the data from a single trial in which half the patients originally starting on placebo cross over into the treated group is given in Figure \ref{fig:Figure1}. 

\textbf{The number of longitudinal measurements in the RCT} \noindent To examine how the number and timing of measurements affect the proposed estimator performance, we consider if additional data collection pretreatment (before time 0) or after time $\tau = 3$ improves efficiency. To evaluate this, we add additional measures in the RCT prior to baseline. We conducted additional simulations where we truncated follow-up and removed observations in the RCT after time $t=4$ (that is, each person has $R_i = 5$ measurements ($T_0, T_1, ...T_4$)) for comparison.

\textbf{RCT inclusion criteria}
We evaluate the performance and sensitivity of our estimators when there are differences in the study populations leading to deviations from the model specifications and assumptions. In this case, our estimand is defined with respect to the trial's target population, which is determined by the individuals who meet the study's specific inclusion and exclusion criteria, such as restrictions on age and pre-treatment NSAA values. For example, individuals with high NSAA scores may be excluded from the RCT if they are not the primary target of the intervention. To evaluate performance, we approximate the true value of this estimand using a large sample generated from this target population. To assess the model's performance under different inclusion criteria, we generate data in two additional scenarios. In the first scenario, subjects with a baseline NSAA value greater than 19 are excluded from the trial, and the baseline data of the included subjects are used in the analysis. In the second scenario, we generate two baseline NSAA values at their initial age. The first value is used for the inclusion screening and is not included in the analysis, while the second value is an independent repeated measure used in the proposed analysis. For these scenarios with a less straightforward target population, the true value of the treatment effect at time $\tau$ for any design is calculated by simulating data from an RCT with 10,000 subjects and taking the difference between the average values of $Y$ at time $\tau$ in the two arms.

\textbf{Distributional differences between the RCT data and natural history data}
To further assess robustness, we consider additional settings where the distributional assumptions for the historical data may differ from the distributional assumptions for the placebo group. We evaluated the scenario in which the historical data exhibit higher NSAA values than patients in the RCT arm. Specifically, we assume the true value of $\beta_0$ in the natural history data is equal to 22 instead of equal to 20. Additionally, we evaluate when the age distribution is different between the two groups (i.e. $Age_{NH}\sim N(3,0.5^2)$ or $Age_{RCT}\sim N(4,0.5^2)$). Finally, we assess when the random effects have greater variability in the natural history data. The simulated data for the historical data has a standard deviation of the random effects (the $\Psi$ matrix detailed in the supplemental material) equal to 1.2 instead of 1.0. After generating such data, we assume the random effect distribution is the same when fitting the model to the total $n = n_{RCT} + n_{NH}$ sample size data.  

\section{Results}
We organize results around the practical decisions a trialist faces in choosing design and analysis methods, and the implications of these choices when the external data does not perfectly match the trial data. In particular, we consider robustness to model violations and focus on the MSE and variability of the estimates in small samples for the  methods described above. 

\subsection{Design Considerations}

\subsubsection*{Impact of baseline, natural history, and crossover data} 
\begin{figure}[H] 
 \centering
\includegraphics[width = 6in]{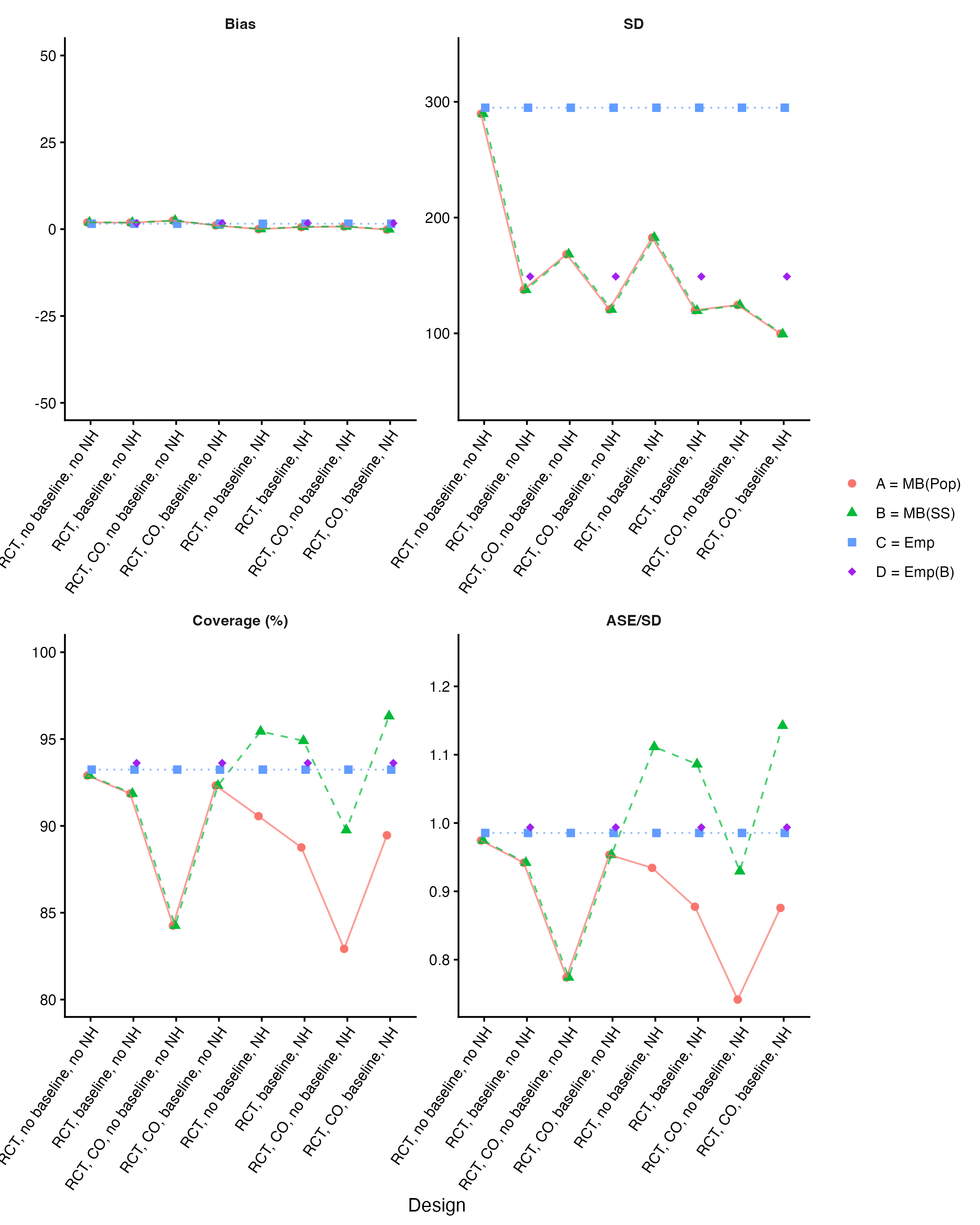}
\caption{ Simulation results: Point estimates, variability and inference (bias$\times 10^{2}$, standard deviation, coverage probability, and ASE/SD ratio) for sample size $n = 20$ across scenarios varying the inclusion of natural history data, baseline measurements, and crossover (CO).}
\label{fig:Figure3}
 \end{figure}

Simulation results show differences in estimation properties (bias, SD, coverage, and ASE:SD ratio) across several scenarios when using model-based methods in Figures \ref{fig:Figure3} and A2. For sample size 20 in Figure \ref{fig:Figure3}, all settings are relatively unbiased with only small variation in bias for Methods MB(Pop) and MB(SS) for different natural history and baseline data configurations. Methods Emp and Emp(B) are expectedly unaffected by these additional data points. Both Methods MB(Pop) and MB(SS) outperform the relatively simple approach, Method Emp, in terms of variability measured by SD of the point estimates. In particular, the SD plot shows large gains in efficiency for the proposed models for settings after the first column (i.e. any setting other than that of no baseline and no natural history data). In cases where baseline data is present, the efficiency improvement from including natural history data is more pronounced for Method MB(Pop) than for Method MB(SS) when there is NH data. Coverage rates for Method MB(Pop) drop below nominal levels when baseline data is absent, especially in the presence of NH data. For both RCT sample sizes 20 and 100, we see that across methods it is generally advantageous in terms of SD to include difference from baseline as the outcome when these data are available, and Method MB(SS) performs particularly well when there is at least baseline data available.

\subsubsection{Sample size in RCT} 
\begin{figure}[H] 
 \centering
 \includegraphics[width = 3in]{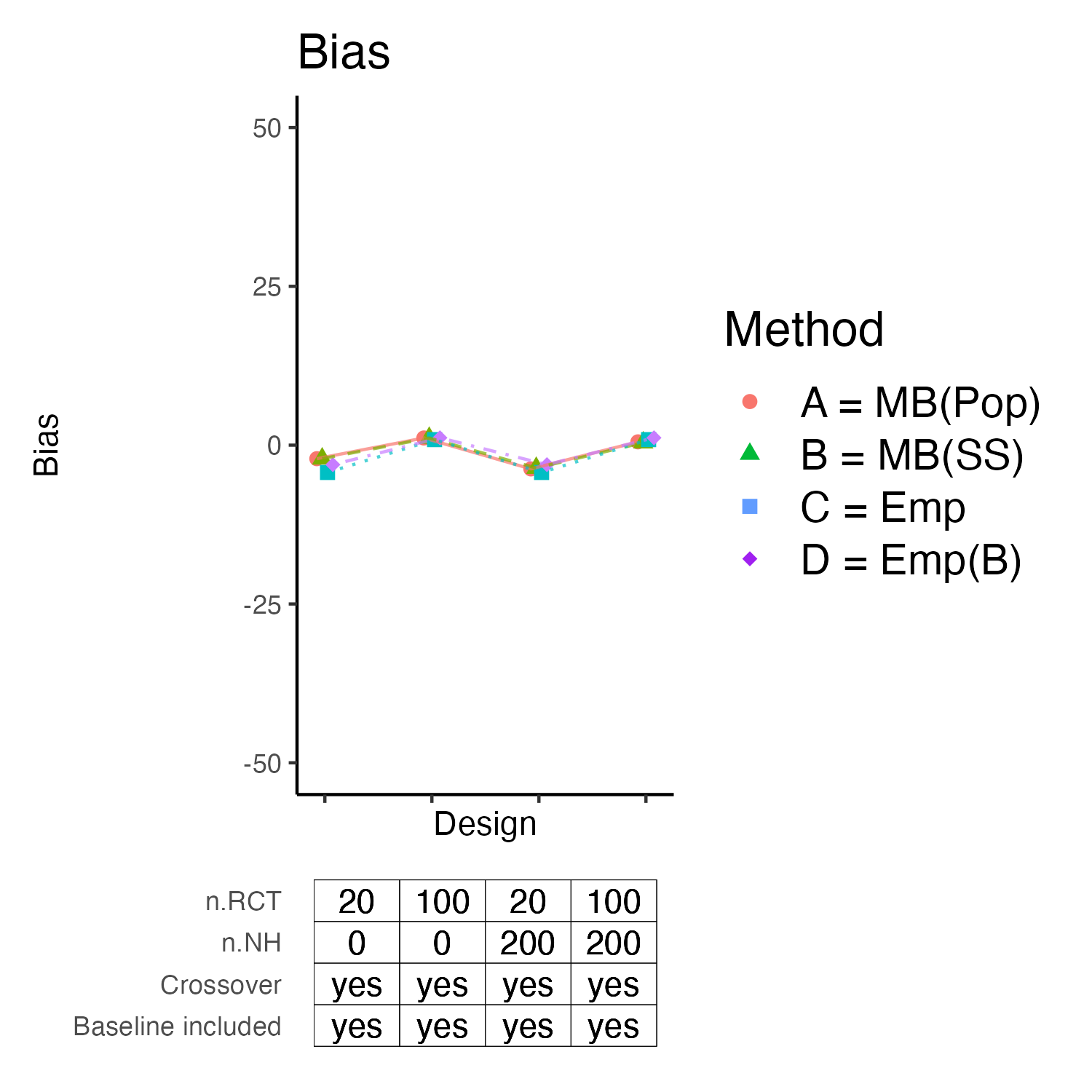}
 \includegraphics[width = 3in]{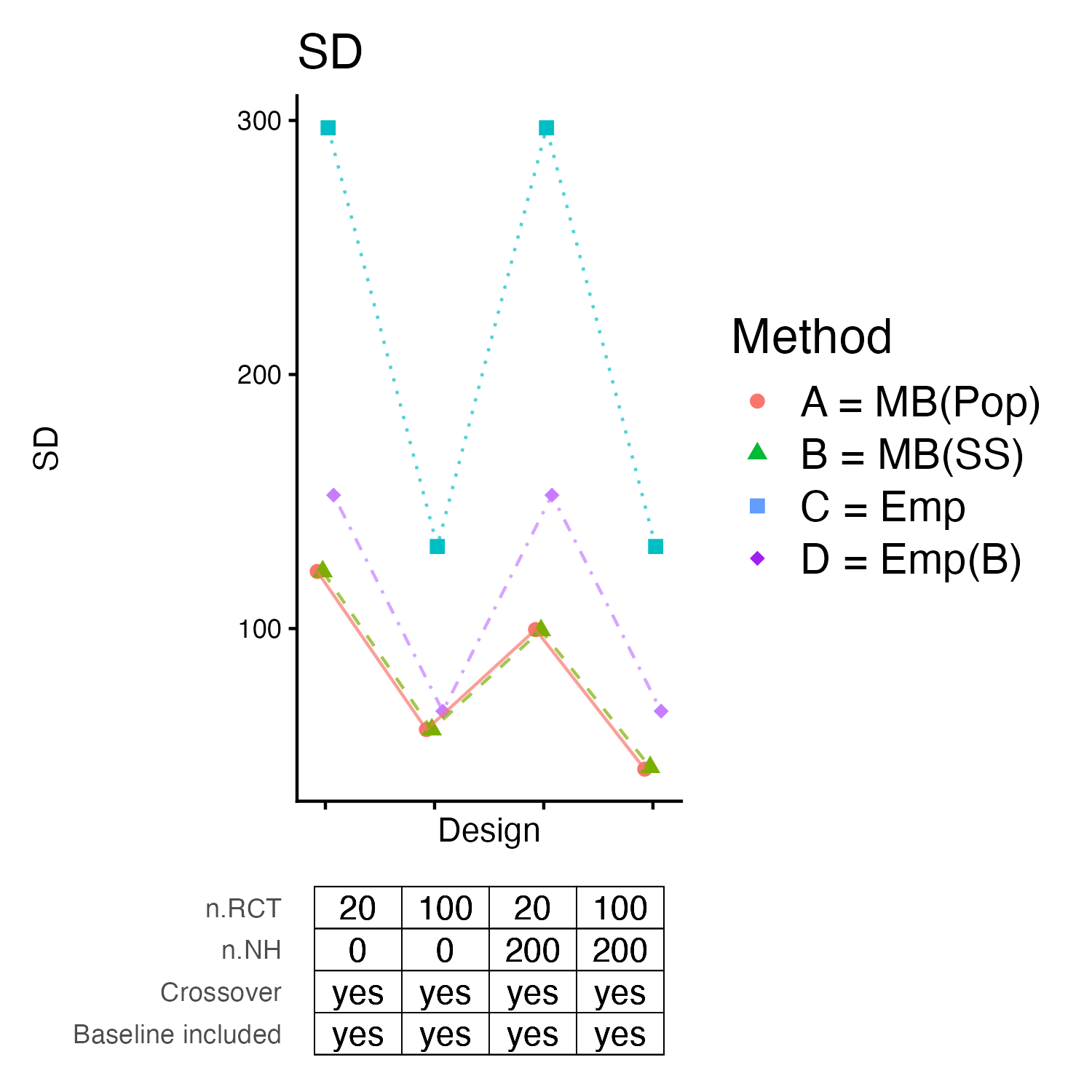}
 \includegraphics[width = 3in]{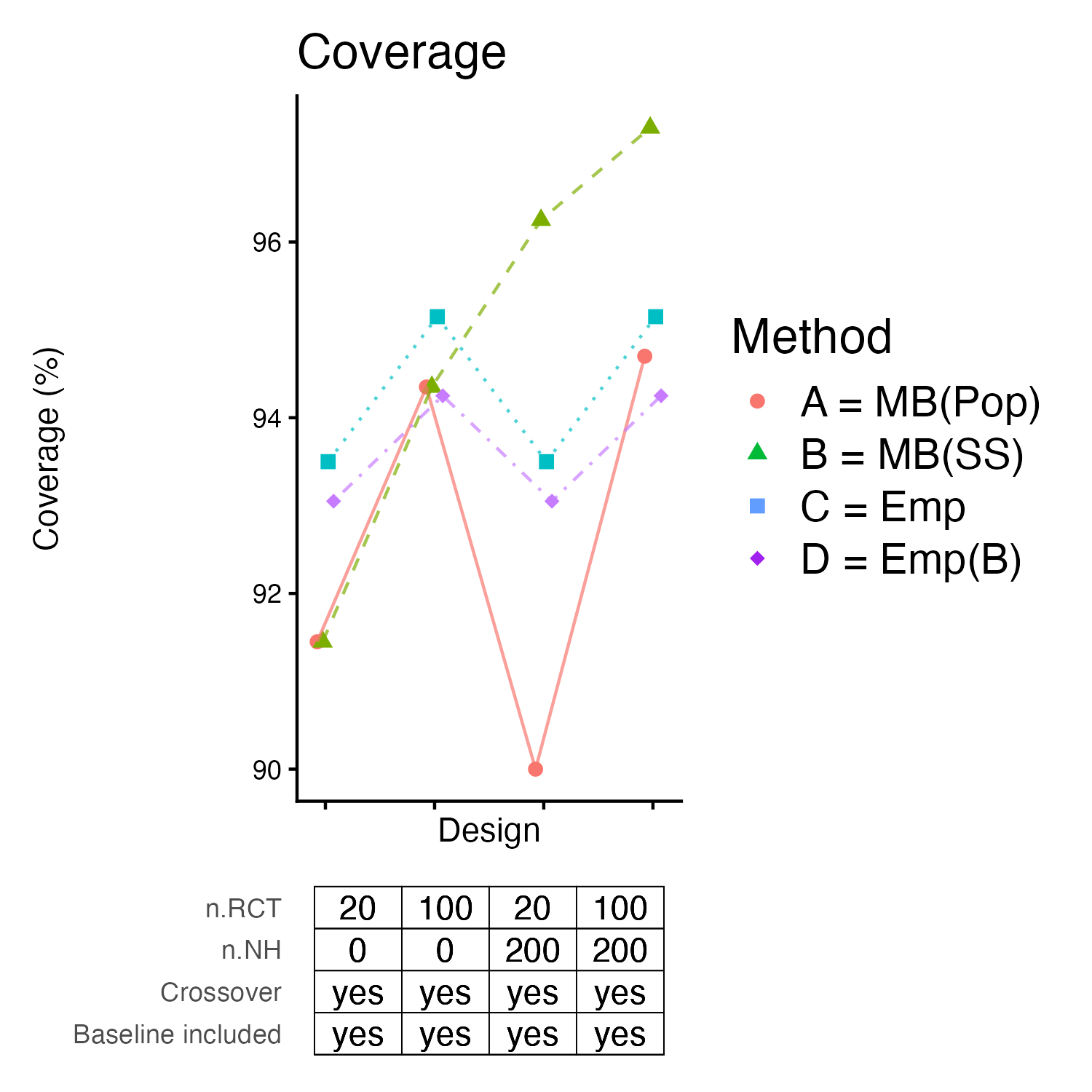}
 \includegraphics[width = 3in]{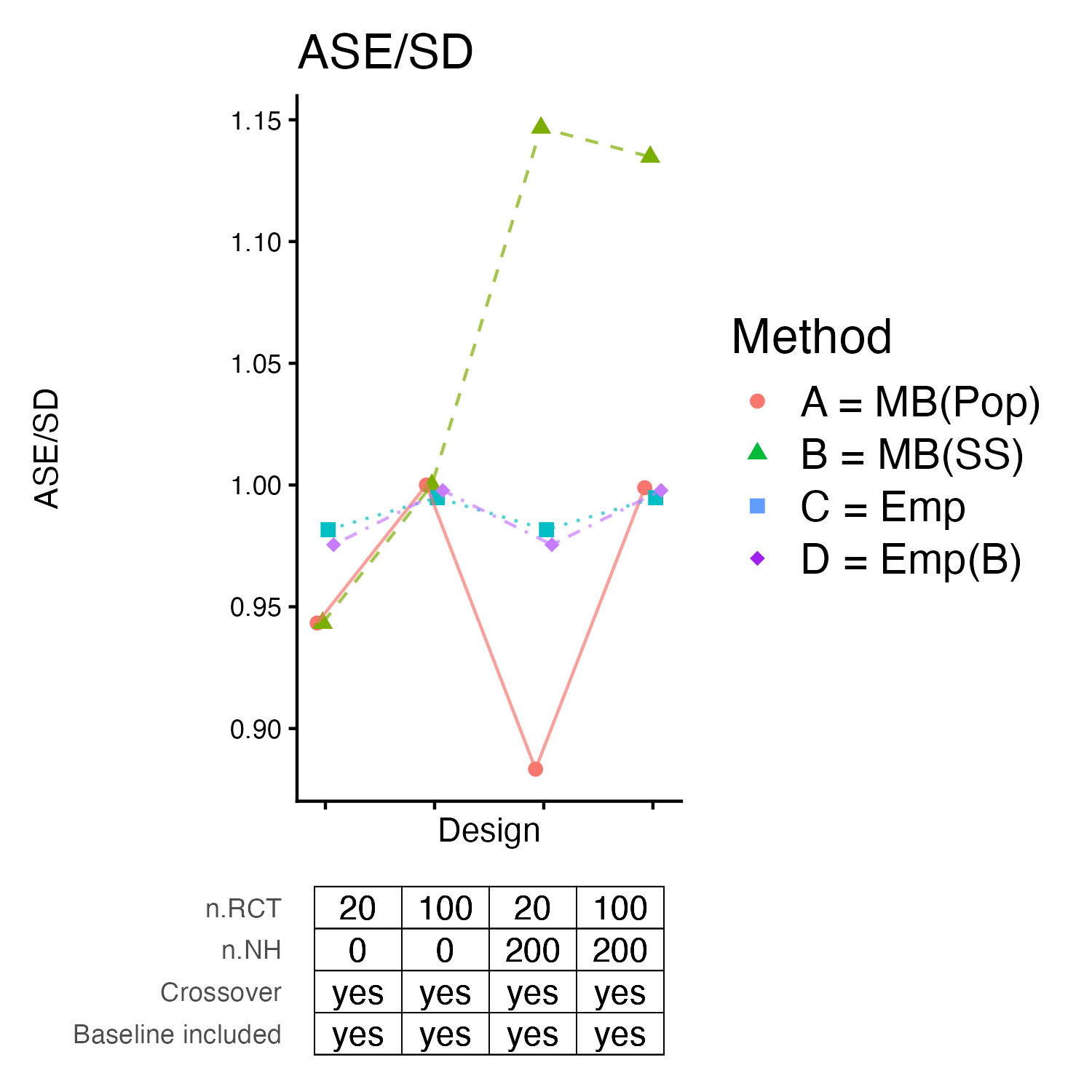}
\caption{ Sample size simulation results comparing 20 to 100 RCT subjects and 0 to 200 NH subjects, with a crossover design and baseline measurement in all four scenarios. Bias$\times 10^{2}$ shown across settings.}
\label{fig:Figure6}
 \end{figure}

Based on Figure \ref{fig:Figure6}, model performance, for bias, variability, and coverage, generally improves when the sample size increases from 20 to 100 for model-based methods. This bias of the results for Methods MB(Pop) and MB(SS) under sample size 20, while still relatively small, indicates that the large sample properties of the estimates from the linear mixed models do not necessarily hold for these small samples. Conversely, the differences for performance for Method Emp(B) rely less on the sample size than other methods, again emphasizing the advantages of using baseline data when available for non-model-based approaches. However, we see clear gains in efficiency by using model-based approaches, as seen by the SD of point estimates across settings and sample sizes. Overall, even at $n = 20$, model-based methods offer meaningful efficiency gains over simple comparisons, although it should be noted that coverage may be slightly below nominal.
 
 \subsubsection{Additional repeated measures} 

From Appendix Figure A6 we see small gains in MSE from having a higher number of post-intervention measurements prior to the evaluation time for Methods MB(Pop) and MB(SS), and similarly small gains in MSE by including additional post-evaluation time measurements for Methods MB(Pop) and MB(SS). The gains are most noticeable at the smaller sample size RCT.
 
From Appendix Figure A7, we find very small differences in MSE by increasing the number of pretreatment measures from only one measure at baseline compared to having one or two additional measures. We also explore whether having additional data after the primary outcome evaluation time, $\tau=3$, affects the statistical properties of the estimated effects. For Methods Emp and Emp(B), this additional data does not impact the results, although there are slight improvements in terms of MSE in this setting with four time points measured for Methods MB(Pop) and MB(SS) under sample size 20. We further investigate the number of additional pre-treatment measures in Appendix Figure A7 and see that for Methods MB(Pop) and MB(SS), both in the RCT-only setting and when historical data is included but find small differences for a given crossover design. The clearest differences between methods are seen between MB(Pop) and MB(SS) when natural history data are included. Method MB(Pop) demonstrates lower MSE than MB(SS) for a given crossover design.

\subsubsection{Type I error and Power} Our results in Appendix Figure A5, including power calculations, support that the simulated treatment effects represent realistic effect sizes for small sample rare disease trials. That is, the treatment effects we generate fall within a plausible range of what could be detected in an actual trial in terms of power and type I error when $n_{RCT} = 20$. Methods MB(Pop) and MB(SS) have similar power when there is no NH data, and both have more power than Method Emp(B), and Method Emp has much smaller power than the other three approaches. When there is NH data, the power of Method MB(Pop) increases. In the absence of natural history data, Methods MB(Pop) and MB(SS) perform very similarly with regard to type I error. However, in the cases where there is natural history data, Method MB(SS) has type I error rates closer to nominal levels for both the small and moderate sample size. In general, as long as there is baseline data, the proposed Method MB(SS) performs well.

\subsection{Robustness: When External Data Doesn't Perfectly Match the Trial}

\begin{figure}[H] 
 \centering

  \includegraphics[width = 4.8in]{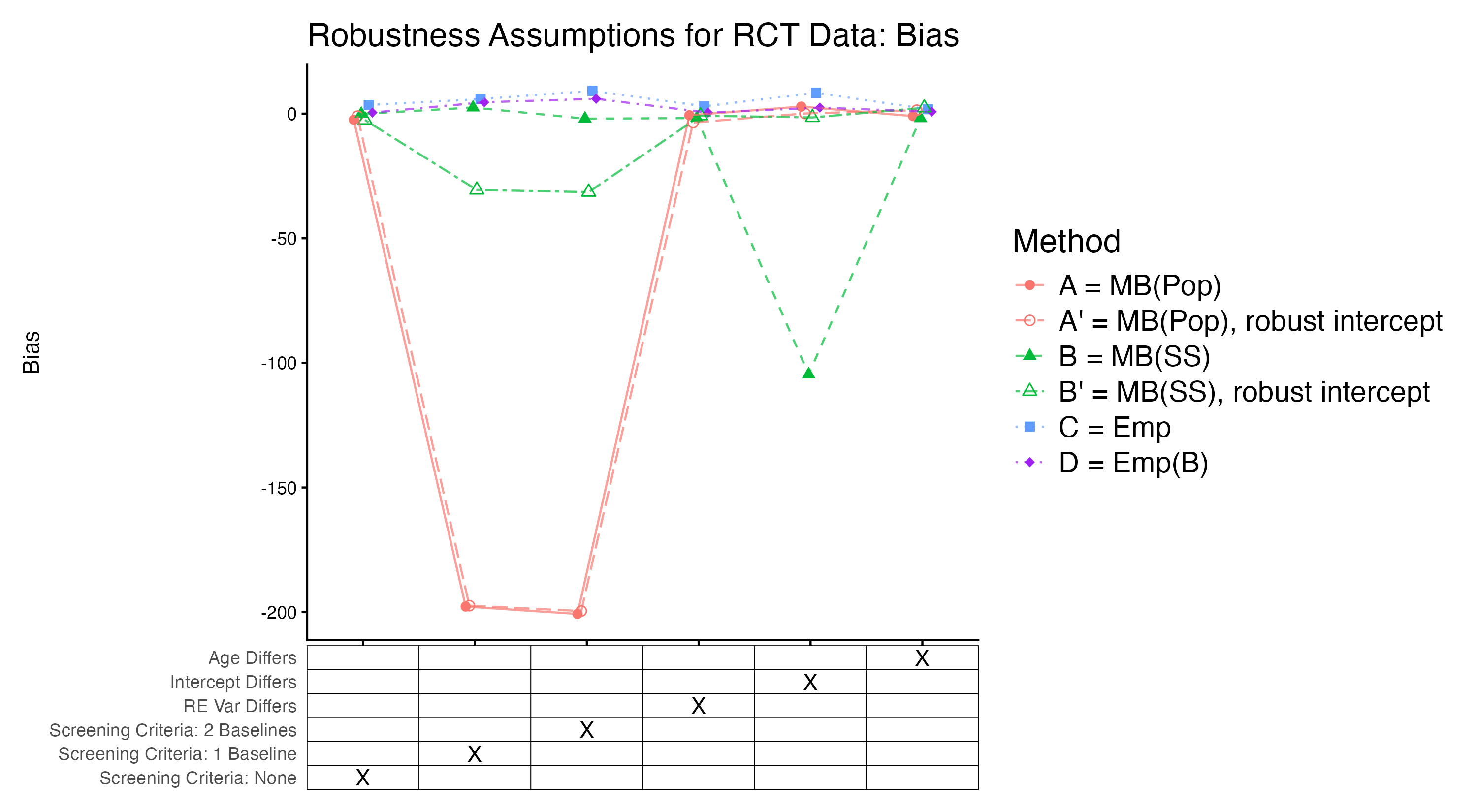}
 \includegraphics[width = 4.8in]{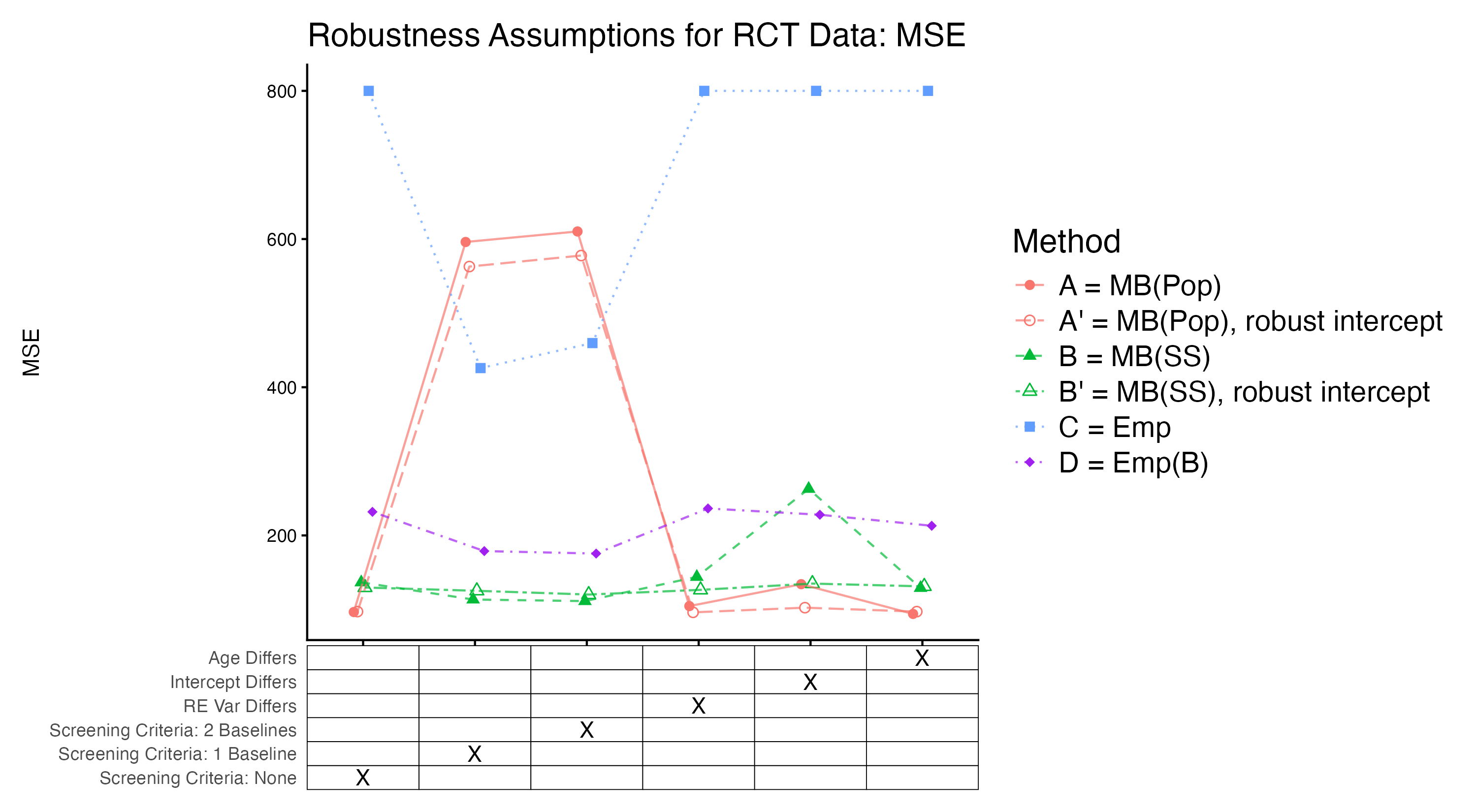}
 \includegraphics[width = 4.8in]{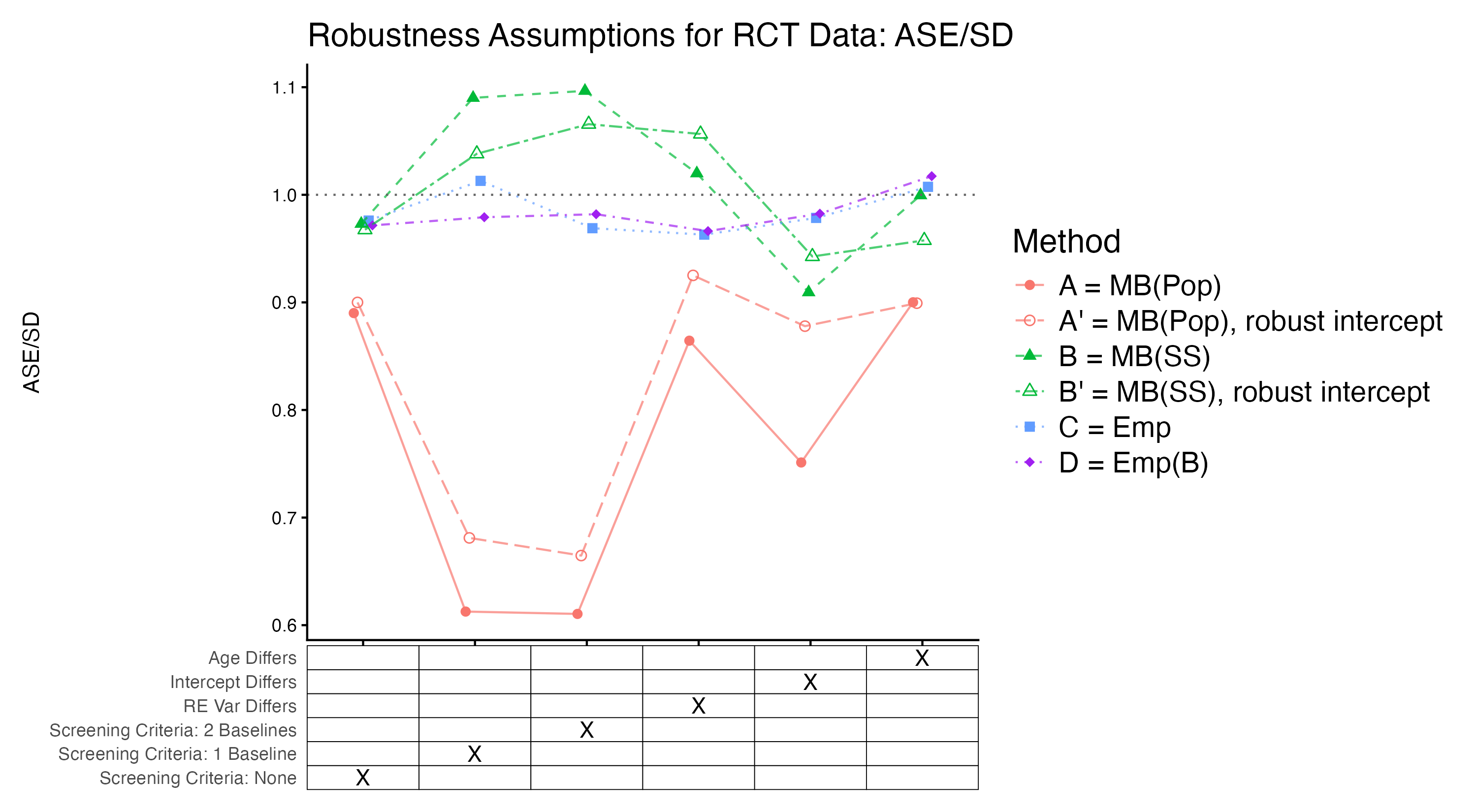}
 
\caption{ Robustness simulation results, $n = 20$ RCT subjects. The left-most panel denotes the standard setting. Note bias$\times 10^{2}$ shown across settings. }
\label{fig:Figure4}
 \end{figure}

The simulation results on the robustness of the methods under consideration are shown in Figures \ref{fig:Figure4} and A3 for sample sizes of 20 and 100, respectively. In all scenarios considered there is NH data, baseline data, and crossover from placebo to treatment design. The first panel shows bias of the estimates, the second the MSE of the estimates, and the third the ASE:SD ratio. In the following sections, we look at how estimates MB(Pop) and MB(SS) perform under respective simulation settings designed to assess robustness and compare them to Methods Emp and Emp(B) in settings where historical and RCT data are less similar and exhibit potential model misspecification.

\subsubsection{Inclusion criteria} 
When we consider ways in which the clinical trial may differ from other cohorts due to screening inclusion criteria based on baseline measurements, there is improvement in the bias, MSE, and ASE:SD ratio when two baselines are used as opposed to only one, which generally exhibits regression-to-the-mean behavior. In the two-baseline scenario, where the screening measurement is excluded from the analysis and an independent baseline is used, Methods MB(Pop) and MB(Pop)' exhibit negative bias while Method MB(SS) remains closer to zero. This reflects BLUP shrinkage toward the unselected population mean. Method MB(SS)' performs similarly to MB(SS) across both screening scenarios. Method Emp performs reasonably well in both settings, whereas Method Emp(B) shows elevated MSE particularly in the one-baseline scenario. Comparing sample sizes of 20 and 100, the methods show noticeably more variability at the smaller sample size, as expected, but with similar directional patterns across scenarios. We additionally evaluated the James-Stein estimator under the two-baseline selection scenario across a range of shrinkage constants. The shrinkage estimator produced MSE values between those of MB(SS) and Emp(B) for all values considered.

\subsubsection{Different age distributions} For simulation results when the age distribution is different between the trial and historical data cohorts, we see improved performance of model-based estimates compared to Emp and Emp(B). The results under different distributions between data sources are similar to the results under no distributional differences, suggesting robustness of all methods. The James-Stein estimator performed similarly to MB(SS) under age-distribution differences, exhibiting little bias and MSE substantially smaller than the empirical estimators. The IPW approach also demonstrated robustness to age-distribution differences, producing estimates with little bias across scenarios. However, compared with the model-based approaches, IPW tended to give less efficient estimation.

\subsubsection{Different intercepts} Another consideration of the robustness of our models is evaluated when we generate historical data with a different intercept than the RCT. The model-based approaches without an additional intercept term show bias when the historical and trial populations differ systematically in their mean response. Results show benefit from including an additional parameter for the intercept in the model-based approaches, and there is no significant loss by including this additional intercept term. We do not observe meaningful bias for any method in this setting using the additional intercept. Method Emp does not perform as well as the others in terms of MSE. This suggests that the additional intercept term in MB(Pop)' is sufficient to absorb the between-population difference, and that any influence on the BLUP target may not affect the  estimates. The results under different intercepts between data sources therefore demonstrate the robustness of the model-based approaches, particularly when the additional intercept term is included, with no meaningful penalty in bias or MSE relative to the standard setting. The James-Stein estimator also showed sensitivity to intercept misspecification.

\subsubsection{Different random effect variance} Lastly, we see the results of generating larger variability in the random effect distribution for historical data (i.e. different random effect distributions for the RCT data and the historical data). Under this type of discrepancy for datasets, we see smaller MSE of our trial estimates using Method  MB(SS) compared to the non-model-based Methods Emp and Emp(B), consistent with the efficiency gains seen in the standard setting. Methods are all very similar in terms of no bias under this scenario. 

\subsection{Model Convergence}

It is important to note that the \texttt{lmer} function and corresponding algorithms in R flagged some model convergence issues. Although some of the warnings may stem from the lack of identifiability of the joint distribution of all random effects, anecdotal evidence suggests that these warnings can also appear for identified models when random effects are difficult to estimate. In addition, the data sets that trigger this warning do not appear to adversely impact the estimates of the parameters or of the treatment effects, suggesting that the models may still be adequately fitted.

\section{Discussion of Practical Recommendations and Limitations}
In this study, we evaluate design and analysis strategies to offer guidance for trialists designing and analyzing small, externally controlled randomized trials with longitudinal outcomes. Overall, our results from the proposed models in simulation studies highlight several important trade-offs when using model-based approaches in this context. Model-based approaches that leverage the longitudinal nature of the data can improve efficiency relative to traditional methods based on simple comparisons of means. Augmenting RCT data with historical or co-data improves efficiency, particularly for Method MB(Pop), compared to relying solely on RCT data, and the gains may depend on the similarity of the data sources. In addition, even without incorporating historical data, simply collecting and modeling a pre-treatment measurement can greatly improve inference of treatment effects for Methods MB(Pop) and MB(SS). From a statistical standpoint, including pre- and post-treatment measures offers valuable information about the underlying correlation structure of our proposed model, which would otherwise remain non-identified, and leads to more precise and stable treatment effect estimates. The comparator IPW was typically less efficient than the proposed model-based approaches in most scenarios, likely because its implementation did not directly leverage the longitudinal structure of the repeated measurements.

It is essential to acknowledge potential biases arising from differences between the historical data and the control arm, and to assess the robustness of our model-based approaches against such differences and potential misspecification. In small samples, the arms of the RCT are likely to differ despite randomization, as balance is not guaranteed. Subjects in the external datasets may differ from those in the RCT in ways not fully considered here, and adjusting for additional covariates may be necessary. Differences in typical outcome values across datasets can be accommodated by using different intercepts, and our framework also allows for more covariates and interaction terms with treatment to address heterogeneity. Our framework is flexible enough to accommodate various trial design strategies and external datasets, and the inherent ability of mixed models to handle varying follow-up and irregular measurement times is a notable strength, particularly when data collection differs between RCT and external data. Method Emp(B), which takes the difference from baseline, is much more efficient than Method Emp, which is based only on the average of the measurements at time $\tau$. However, Method Emp(B) is not applicable for all subjects if even a small fraction are missing baseline values, and neither method works if some subjects do not have an observation at time $\tau$, while Methods MB(Pop) and MB(SS) naturally accommodate this type of missingness through the modeling framework.

Overall, simulation results suggest that Method MB(SS) offers a useful balance between efficiency and robustness compared to empirical methods (Methods Emp and Emp(B)) for many settings. Although less efficient than the simpler model-based estimate (Method MB(Pop)) in some cases, it often has more robustness due to the inclusion of the subject specific random effects for those in the RCT. These allow the estimate to focus on the RCT target population while still borrowing information from external data for estimation of model parameters.

For the approaches considered, inference relies on asymptotic distributions. The model-based estimates show some inaccuracy in very small samples, particularly for the $n_{RCT}=20$ setting, where the coverage rate of nominal 95\% intervals is typically between 91\% to 95\%, though it can drop to $\approx 83\%$. When $n_{RCT}=100$ coverage is much closer to the nominal level. While small sample corrections exist for the simple empirical average methods (Emp and Emp(B)) based on $t$ distributions and Satterthwaite approximations, developing small sample corrections for the model-based approaches remains an important area for further research. 

More broadly, standard practice in statistical modeling is to estimate all model parameters and express the quantity of interest as a function of them, with inference relying on asymptotic or approximate methods in either a Frequentist or Bayesian approach. This relies on correct model specification, which may be hard to pre-specify in practice, and goodness-of-fit procedures become important. In this setting, strict type 1 error control may be difficult to guarantee. As a result, it may be useful to base decisions on other performance metrics derived from estimates rather than hypothesis tests, such as MSE, which may improve even in the presence of some bias. Future considerations may explore non-parametric or Bayesian extensions, such as power priors, commensurate priors, and approaches with adaptive weighting of historical data (Ibrahim and Chen 2000; Hobbs et al. 2012), particularly when the external data may not be entirely representative or comparable. Lastly, while our conclusions are supported by simulation studies, they depend on specific modeling assumptions and their generalizability cannot be guaranteed. In particular, future work could evaluate performance under other model misspecification or unmeasured sources of heterogeneity between the RCT and external populations.

We also investigated whether shrinkage estimators could improve performance and provide a principled trade-off of bias and variance. Across simulation scenarios considered, this approach did not consistently outperform individual estimators. {In additional simulations involving selection criteria based on baseline measurements across a range of shrinkage constants, performance of the shrinkage estimator was between the respective model estimator and the empirical estimator. This suggests shrinkage may be most beneficial when model-based and empirical estimators have complementary strengths.} Related work by Han et al. (2024) in data integration settings shows James-Stein style estimators can achieve smaller MSE in comparison to the component methods. Establishing further theoretical results in the current setting, including the optimal choice of the shrinkage parameter and construction of valid confidence intervals as Rosenman et al. (2023) did in the case of combining treatment effect estimates from separate observational and RCT data is a promising area of future research. Our framework also allows the inclusion of additional datasets, such as experimental cohorts of treated patients without a concurrent placebo group. Other extensions of this work could include formal optimization of the timing of treatment effect evaluation or crossover, as well as incorporating this framework with external datasets into the evaluation of surrogate markers for trials where intermediate endpoints are also measured (Roberts et al. 2022).
\newpage
 
\section*{Figures and Tables}

 \newpage

\newgeometry{left=.7in,right=.7in,top=.4in,bottom=.9in,nohead}
\newpage

\newpage

 \restoregeometry
 \newpage

\newpage
\section*{References}

\begin{enumerate}

\item Bates, D., Maechler, M., Bolker, B., Walker, S. (2015), Fitting Linear Mixed-Effects Models Using lme4, Journal of Statistical Software, 67(1), 1-48.
\item Croatti, A., Gabellini, M., Montagna, S., and Ricci, A. (2020), On the integration of agents and digital twins in healthcare, Journal of Medical Systems, 44(9), 161.
\item Fang, Y., and Zhong, S. (2023), The targeted virtual control approach for single-arm clinical trials with external controls, Statistics in Biopharmaceutical Research, 1-10.
\item Fouarge, E., Monseur, A., Boulanger, B., Annoussamy, M., Seferian, A. M., De Lucia, S., Lilien, C., Thielemans, L., Paradis, K., Cowling, B., Freitag, C., Carlin, B., Servais, L. (2021), Hierarchical Bayesian modelling of disease progression to inform clinical trial design in centronuclear myopathy, Orphanet Journal of Rare Diseases, 16(1), 1-11.
\item Gagnon-Bartsch, J. A., Sales, A. C., Wu, E., Botelho, A. F., Erickson, J. A., Miratrix, L. W., and Heffernan, N. T. (2023), Precise unbiased estimation in randomized experiments using auxiliary observational data, Journal of Causal Inference, 11(1), 20220011.
\item Green, E. J., Strawderman, W. E. (1991). A James-Stein type estimator for combining unbiased and possibly biased estimators. Journal of the American Statistical Association, 86(416), 1001-1006.
\item Han, P., Li, H., Park, S. K., Mukherjee, B., and Taylor, J. M. G. (2024), Improving prediction of linear regression models by integrating external information from heterogeneous populations: James–Stein estimators, Biometrics, 80(3).
\item Han, P., Li, H., and Taylor, J. M. G. (2025), Integrating External Summary Information via James-Stein Shrinkage, Statistica Sinica, 38(2).
\item Harville, D. A. (1977), Maximum likelihood approaches to variance component estimation and to related problems, Journal of the American Statistical Association, 72, 320-340.
\item Henderson, C. R. (1984), Applications of Linear Models in Animal Breeding, University of Guelph.
\item Hobbs, B. P., Sargent, D. J., and Carlin, B. P. (2012), Commensurate Priors for Incorporating Historical Information in Clinical Trials Using General and Generalized Linear Models, Bayesian Analysis, 7(3), 639–674.
\item Ibrahim, J. G., and Chen, M. H. (2000), Power prior distributions for regression models, Statistical Science, 15(1), 46-60.
\item James, W., and Stein, C. (1961). Estimation with quadratic loss. In Proceedings of the Fourth Berkeley Symposium on Mathematical Statistics and Probability, Vol. 1, pp. 361-379.
\item Karlsson, R., De Bartolomeis, P., Dahabreh, I. J., and Krijthe, J. H. (2025). Robust estimation of heterogeneous treatment effects in randomized trials leveraging external data. arXiv preprint arXiv:2507.03681
\item Karlsson, R., Wang, G., De Bartolomeis, P., Krijthe, J. H., and Dahabreh, I. J. (2024). Robust integration of external control data in randomized trials. arXiv preprint arXiv:2406.17971.
\item McDonald, C. M., Sajeev, G., Yao, Z., McDonnell, E., Elfring, G., Souza, M., et al. (2020), Deflazacort vs prednisone treatment for Duchenne muscular dystrophy: a meta‐analysis of disease progression rates in recent multicenter clinical trials, Muscle and Nerve, 61(1), 26-35.
\item Mendell, J. R., Khan, N., Sha, N., Eliopoulos, H., McDonald, C. M., Goemans, N., et al. (2021), Comparison of long-term ambulatory function in patients with Duchenne muscular dystrophy treated with eteplirsen and matched natural history controls, Journal of Neuromuscular Diseases, 8(4), 469-479.
\item Monseur, A., Carlin, B. P., Boulanger, B., Seferian, A., Servais, L., Freitag, C., and Thielemans, L. (2022), Leveraging natural history data in one-and two-arm hierarchical Bayesian studies of rare disease progression, Statistics in Biosciences, 14(2), 237-258.
\item Muntoni, F., Signorovitch, J., Sajeev, G., Goemans, N., Wong, B., Tian, C., et al. (2022), Real-world and natural history data for drug evaluation in Duchenne muscular dystrophy: suitability of the North Star Ambulatory Assessment for comparisons with external controls, Neuromuscular Disorders, 32(4), 271-283.
\item Muntoni, F., Signorovitch, J., Sajeev, G., Lane, H., Jenkins, M., Dieye, I., et al. (2023), DMD genotypes and motor function in duchenne muscular dystrophy: a multi-institution meta-analysis with implications for clinical trials, Neurology, 100(15), e1540-e1554.
\item Neuenschwander, B., Roychoudhury, S., and Schmidli, H. (2016), On the use of co-data in clinical trials, Statistics in Biopharmaceutical Research, 8(3), 345-354.
\item Pocock, S. J. (1976), The combination of randomized and historical controls in clinical trials, Journal of Chronic Diseases, 29, 175–188.
\item Qi, H., Rizopoulos, D., Lesaffre, E., and van Rosmalen, J. (2022), Incorporating historical controls in clinical trials with longitudinal outcomes using the modified power prior, Pharmaceutical Statistics, 21(5), 818-834.
\item Roberts, E. K., Elliott, M. R., and Taylor, J. M. G. (2022), Solutions for surrogacy validation with longitudinal outcomes for a gene therapy, Biometrics, 79(3), 1840-1852.
\item Robins, J. M., Hernán, M. A., and Brumback, B. (2000). Marginal structural models and causal inference in epidemiology. Epidemiology, 11(5), 550-560.
\item Rosenbaum, P. R., and Rubin, D. B. (1983). The central role of the propensity score in observational studies for causal effects. Biometrika, 70(1), 41-55. 
\item Rosenman, E. T., Basse, G., Owen, A. B., and Baiocchi, M. (2023). Combining observational and experimental datasets using shrinkage estimators. Biometrics, 79(4), 2961-2973.
\item Shi, L., Pang, H., Chen, C., and Zhu, J. (2025), rdborrow: an R package for causal inference incorporating external controls in randomized controlled trials with longitudinal outcomes, Journal of Biopharmaceutical Statistics, 35(6), 1043-1066.
\item Viele, K., Berry, S., Neuenschwander, B., Amzal, B., Chen, F., Enas, N., Hobbs, B., Ibrahim, J. G., Kinnersley, N., Lindborg, S., Micallef, S., Roychoudhury, S., and Thompson, L. (2014). Use of historical control data for assessing treatment effects in clinical trials. Pharmaceutical statistics, 13(1), 41–54.
\item Wang, C., Li, H., Chen, W. C., Lu, N., Tiwari, R., Xu, Y., and Yue, L. Q. (2019), Propensity score-integrated power prior approach for incorporating real-world evidence in single-arm clinical studies, Journal of Biopharmaceutical Statistics, 29(5), 731-748.
\item Zhang, L., Wang, Z., Wang, L., Cui, L., Sokolove, J., and Chan, I. (2022), A Simple Approach to Incorporating Historical Control Data in Clinical Trial Design and Analysis, Statistics in Biosciences, 14(2), 216-236.
\item Zhou, X., Pang, H., Drake, C., Burger, H. U., and Zhu, J. (2024), Estimating treatment effect in randomized trial after control to treatment crossover using external controls, Journal of Biopharmaceutical Statistics, 34(6), 893–921.
\item Zhou, X., Zhu, J., Drake, C., and Pang, H. (2025), Causal estimators for incorporating external controls in randomized trials with longitudinal outcomes, Journal of the Royal Statistical Society: Series A (Statistics in Society), 188(3), 791–818.
\end{enumerate}

\end{document}